\documentclass[10pt,prb,twocolumn,superscriptaddress,preprintnumbers,amsmath,amssymb,floatfix]{revtex4-2}

\usepackage{amsmath}
\usepackage{mathrsfs}

\DeclareFontFamily{U}{calligra}{}
\DeclareFontShape{U}{calligra}{m}{n}{<->callig15}{}

\usepackage[T1]{fontenc}
\usepackage{currvita}

\usepackage{graphics,amssymb,amsmath,epsfig,color}
\usepackage{graphicx}
\usepackage{bm}

\usepackage{dcolumn}
\usepackage{bm}
\usepackage{float}
\usepackage{natbib}

\usepackage[export]{adjustbox}

\usepackage{braket}
\setcitestyle{square}

\usepackage{graphicx}
\usepackage{dcolumn}
\usepackage{bm}
\usepackage{float}
\usepackage{natbib}

\setcitestyle{square}
\usepackage{orcidlink}

\usepackage{xcolor}

\usepackage{hyperref}
\hypersetup{colorlinks=true, linkcolor=blue, citecolor=blue, urlcolor=blue}

\begin{document}

\title{High-throughput Density Functional Theory screening of transparent ferromagnets}

\newcommand{\bochum}{Research Center Future Energy Materials and Systems of the University Alliance Ruhr and Interdisciplinary Centre for Advanced Materials Simulation, Ruhr University Bochum, Universit\"{a}tsstra{\ss}e 150, D-44801 Bochum, Germany}

\author{Mauro Fava\orcidlink{0000-0002-3461-1585}}
\email{Mauro.Fava@ruhr-uni-bochum.de}
\affiliation{\bochum}
\author{Miguel A. L. Marques\orcidlink{0000-0003-0170-8222}}
\email{miguel.marques@rub.de}
\affiliation{\bochum}
\date{\today}

\begin{abstract}
The search for transparent ferromagnetic materials offers promising opportunities for multifunctional optical, magnetic, and spintronic technologies, but remains challenging due to the competing requirements of robust ferromagnetism and large electronic band gaps. Here, we develop a high-throughput Density Functional Theory workflow to identify candidate transparent ferromagnets by combining electronic-structure screening with first-principles calculations of magnetic exchange interactions. Starting from 3600 magnetic compounds on or close to the convex hull of thermodynamic stability extracted from the Alexandria Database, we calculate isotropic exchange parameters within a Heisenberg framework and assess magnetic stability through magnon spectra and Curie temperature estimates. Applying a band-gap and magnetic stability screening, we identify eleven potential transparent ferromagnetic candidates with Monte Carlo Curie temperatures (including spin-orbit coupling) between 36 and 168 K. We discuss their features, the role of the spin-orbit interaction in tuning the Curie temperature and the competition with alternative antiferromagnetic phases.
These results highlight the potential and limitations of DFT high-throughput approaches for discovering intrinsically magnetic wide-gap materials.
\end{abstract}

\maketitle

\section{Introduction}

Transparent functional materials have attracted considerable attention owing to their ability to combine optical transparency with additional electronic, magnetic, or optical functionalities within a single material. Such multifunctional materials are of great interest for next-generation technologies, including wearable devices, smart displays, magneto-optical components, and spintronic applications~\cite{10.1021/acs.chemrev.3c00139,ma5040661,https://doi.org/10.1002/advs.202505133,Ming2022TransparentNanoceramics,BHARDWAJ2025416596,FUKUMURA200462}. In particular, transparent ferromagnets represent a unique class of materials in which spontaneous magnetization coexists with high optical transparency, enabling the development of multifunctional devices that integrate magnetic information storage and manipulation with optical and electronic functionalities.

The search for transparent magnetic materials is not entirely new. As early as the 1970s, ferric borate (FeBO$_3$) and ferric fluoride (FeF$_3$)~\cite{Wolfe1970} were recognized as optically transparent magnets with magnetic ordering temperatures above room temperature. However, neither compound is an intrinsic ferromagnet. FeBO$_3$ is a canted antiferromagnet exhibiting a weak ferromagnetic moment arising from spin canting induced by the Dzyaloshinskii-Moriya interaction (DMI)~\cite{PhysRevB.107.214433,Dmitrienko2014}, while FeF$_3$ adopts a canted antiferromagnetic ground state~\cite{Wolfe1970}. These early discoveries demonstrated that optical transparency can coexist with robust magnetic order, but also highlighted the difficulty of realizing intrinsic transparent ferromagnetism.
Much work has instead been done in the context of doped or alloyed semiconductors. It has been reported that wide band gap compounds GaN, GaP and ZnO become ferromagnets up to room temperature once doped with Mn~\cite{Pearton2003}. Analogously, efforts to understand how diluted wide band gap semiconductors can be turned magnetic have been reviewed~\cite{RevModPhys.82.1633}.
More recently, nanogranular Fe$_9$Co$_5$Al$_{19}$F$_{67}$ films, consisting of ferromagnetic FeCo nanoparticles embedded in an aluminum fluoride matrix, exhibit room-temperature ferromagnetism together with high optical transparency and a tunable magneto-optical response~\cite{Kobayashi2016}. Transparent or semitransparent thin films based on iron oxides, including magnetite (Fe$_3$O$_4$)~\cite{YAZDI20112531}, and the $\epsilon$-Fe$_2$O$_3$~\cite{Ohkoshi2015} and maghemite $\gamma$-Fe$_2$O$_3$~\cite{doi:10.1126/science.257.5067.219} phases of ferric oxide, have also been investigated. Nevertheless, these systems generally rely on nanostructuring or reduced film thickness to achieve optical transparency and therefore differ from intrinsically transparent bulk ferromagnetic materials possessing wide electronic band gaps. Additionally, the presence of a large magnetization and that of transparency appear to compete~\cite{Kobayashi2016} in these iron oxide systems.

The difficulty of having transparent ferromagnets, possibly with large magnetic moment and Curie temperature above room temperature, lies in the fact that ferromagnetism and optical transparency are usually competing. Conventional ferromagnets are very often metals, where partially occupied electronic bands are responsible for both the magnetic ordering and the abundance of free carriers. As such, a ferromagnetic state may arise due to, namely, the Stoner criterion and lead to long-range interactions involving free carriers (RKKY interaction). Conversely, transparent materials are generally wide-band-gap insulators or semiconductors with sufficiently large band gaps (typically above 3 eV) to suppress electronic excitations in the visible spectral range. Furthermore, when magnetic moments are present in insulating compounds, an antiferromagnetic state is often stabilized according to the Goodenough-Kanamori-Anderson rules~\cite{Goodenough1955,KANAMORI195987}. Consequently, thermodynamically stable intrinsic transparent ferromagnets can be expected to be rare, as their existence relies on a subtle interplay between crystal structure, chemical composition, orbital hybridization, and magnetic exchange interactions, making the rational design of such materials particularly challenging. 

In this work, to identify potential candidates, we apply the following high-throughput workflow. Relying on the Alexandria database~\cite{Cavignac_2026}, we extract a set of 3600 compounds on or close to the convex hull of thermodynamic stability and with a Density Functional Theory (DFT) magnetic moment larger than 1 $\mu_B$. 
For each candidate we then calculate the isotropic exchange interactions function $J_{ij}$ between spin pairs. Calculations with and without spin-orbit coupling (SOC) are compared. The exchange parameters are then used to calculate the magnon band structure and probe the stability of the DFT magnetic ground state~\cite{Tellez-Mora2024}. 
Focusing on high-temperature transparent ferromagnets, we thus extract and discuss eleven potential stable and wide band gap ($\gtrsim$ 3 eV) ferromagnetic candidates.

\section{Methods}

We probe the Alexandria Database~\cite{Cavignac_2026} for compounds on or close to the convex hull of thermodynamic stability, having up to four different atomic species and a magnetic moment larger than 1 $\mu_B$. Calculations at this level, also involving structural relaxation, were performed with the VASP software, thus using the projector augmented wave (PAW) formalism~\cite{PhysRevB.47.558,PhysRevB.54.11169,PhysRevB.59.1758}. The generalized gradient approximation (GGA) in the Perdew-Burke-Ernzerhof (PBE) flavor~\cite{PhysRevLett.77.3865} was used. 
Hence, we extracted a dataset of 3600 compounds having the aforementioned features and calculated the site-resolved Hamiltonian for each with the Siesta code~\cite{Soler_2002,garcia2020siesta}, using a Double-$\zeta$ polarized (DZP) basis set and a Mesh Cutoff of 300 Ry. 
Throughout our calculations we also employed full-relativistic, norm-conserving PseudoDojo pseudopotentials~\cite{VANSETTEN201839} (v0.4) and once again the PBE exchange-correlation functional. 
We also adopted a reciprocal spacing parameter of 0.2 \AA$^{-1}$ to determine the k-points grid for each compound.
Furthermore, we did not include any Hubbard correction throughout the compounds screening process, due to the arbitrariness of the choice of the $U$ parameter.
Much like in the preceding VASP calculations, a collinear ferromagnetic spin configuration was initialized and self-consistently relaxed for all compounds. The results from the Siesta calculations were finally used in combination with the TB2J code~\cite{He2021} to extract the isotropic magnetic exchange parameters $J_{ij}$ as a function of the spin distance, as per the magnetic force theorem~\cite{Liechtenstein1987,Ebert_2011}. 
We stress that we consider only the majority spin sub-lattice - namely, the species with the largest spin - for the calculation of the $J_{ij}$, hence neglecting minority spins and ligand effects. 
The exchange parameters $J_{ij}$ are defined through the Heisenberg Hamiltonian $H = -\sum_{i \neq j} J_{ij}\, \mathbf{e}_i \cdot \mathbf{e}_j$, where $\mathbf{e}_i$ is the unit vector along the magnetic moment of site $i$ and positive $J_{ij}$ favours ferromagnetic alignment. These were then used to evaluate the stability of the proposed ferromagnetic ground state via magnons calculations~\cite{Tellez-Mora2024}. To screen transparent ferromagnets candidates, alongside band gaps already reported in Alexandria, we adopted a common mean field expression for the Curie temperature:

\begin{equation}
T_C = \frac{2}{3k_B}
\max_{\mathbf{q}} \left\{
\lambda_{\max}\left[\mathbf{J}(\mathbf{q})\right]
\right\}
\end{equation}

Where $k_B$ is the Boltzmann constant and $\lambda_{\max}\left[\mathbf{J}(\mathbf{q})\right]$ is the largest eigenvalue of the exchange function. 
Importantly, and since Density Functional Theory in the PBE-GGA flavour is known to underestimate the electronic band gap, we additionally considered a subset of materials having a PBE gap in between 1.5 and 3 eV, then recalculated using the modified Becke-Johnson (mBJ) exchange correlation potential~\cite{PhysRevLett.102.226401}. For another subset instead, we finally considered a Hubbard-U correction (U = 6 eV) following the rotational invariant Dudarev scheme~\cite{PhysRevB.57.1505} to reveal the opening of a large gap.
The PBE band gaps are those reported in the Alexandria database, while the mBJ and DFT+$U$ gaps were recalculated with VASP at the Alexandria geometries. Unless otherwise stated, the $4f$ electrons of Er, Ho and Tm are treated as core states in the VASP calculations.

As mean-field expressions tend to strongly overestimate the true $T_c$, to assess their finite-temperature magnetic properties we performed classical spin Monte Carlo simulations using an in-house built code, sampling 100 temperatures from 10 K to 300 K. 
Our simulations start with a coarse stage where each temperature is explored starting from a random spin configuration, using the Metropolis criterion for acceptance or rejection over 10000 steps. 
We then perform 1000 annealing steps, where we retain the latest spin configuration as a starting point, and progressively equilibrate at larger temperatures from 10 K up to 300 K. Finally, we perform a production stage of 60000 steps at each temperature to extract the magnetization, heat capacity and susceptibility.
In our case, among the Siesta+TB2J obtained exchange functions, all $J_{ij}$ pairs were considered, that is beyond the nearest neighbour case. The simulations were therefore carried out using a $10\times10\times10$ supercell to capture beyond mean-field effects and obtain a more reliable estimate of the magnetic transition temperature. Finally, this procedure is repeated in presence of the spin-orbit coupling, so that the effect of the latter on the Curie temperature can be assessed. 
In particular, while in presence of SOC we can calculate also the anisotropic tensor and the Dzyaloshinskii-Moriya interaction (DMI), we generally find that the isotropic exchange is still the main contribution to magnetic interaction, which is thus the only term included in our SOC-including Monte Carlo simulations.

\section{Results}


\begin{figure*}[t]
\centering

\includegraphics[width=\textwidth]{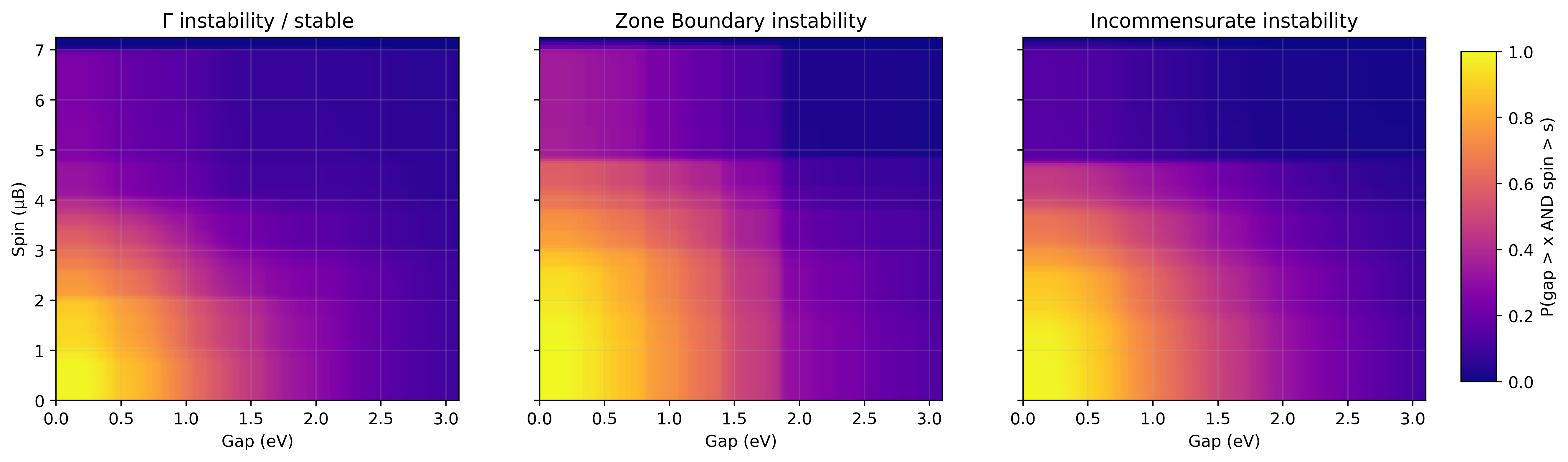}

\vspace{0.3cm}

\includegraphics[width=\textwidth]{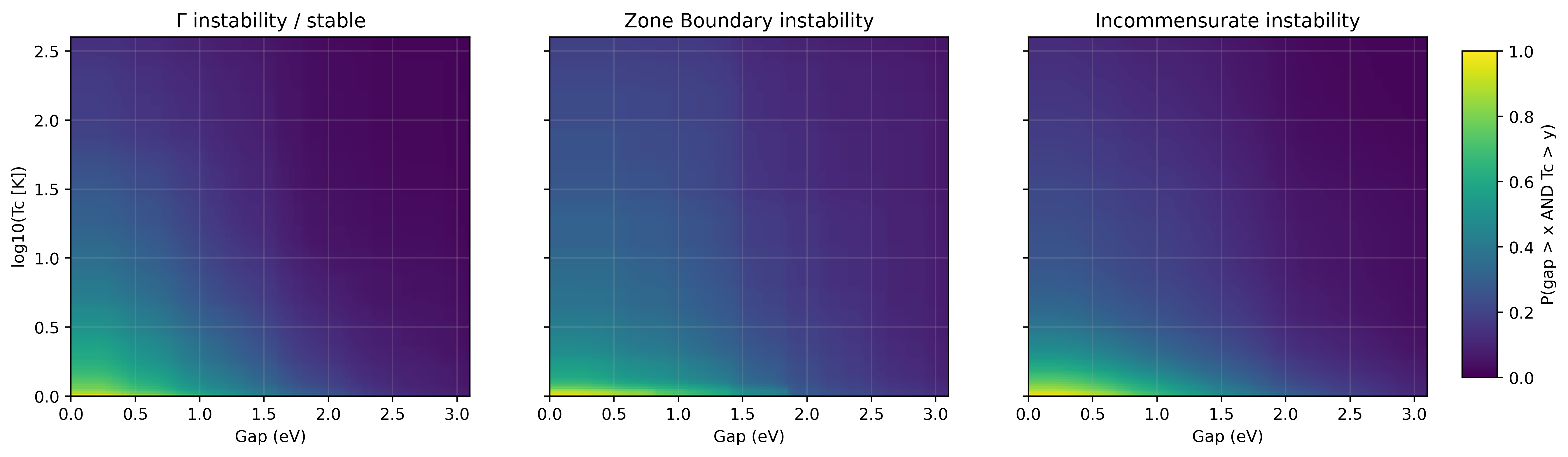}

\caption{Survival probability analysis of magnetic materials based on electronic and magnetic descriptors. Ferromagnets, soft-$\Gamma$ magnons systems, antiferromagnets and incommensurate magnets amount to 618, 73, 383 and 2441 data-points respectively.  
The upper panels show the survival probability $P(\mathrm{gap} > x, \mathrm{spin} > s)$ for compounds classified according to their magnon spectrum: stable or with an instability at $\Gamma$ (left), with a zone-boundary instability (middle), and with an incommensurate instability (right), where the colour scale represents the fraction of materials satisfying simultaneous constraints on band gap and magnetic moment. The lower panels show the corresponding survival probability landscape $P(\mathrm{gap} > x, T_c > y)$, using the electronic gap and mean-field Curie temperature as descriptors (note the logarithmic scale for $T_c$). The colour scale represents the fraction of compounds satisfying simultaneous constraints on band gap and magnetic transition temperature.}
\label{fig:survival_probability_analysis}
\end{figure*}

\textit{Statistical Analysis--.}
Figure~\ref{fig:survival_probability_analysis} shows the joint survival probability functions $P(\mathrm{gap} > x, \mathrm{spin} > s)$ and $P(\mathrm{gap} > x, T_c > y)$, where spin denotes the total magnetic moment and $T_c$ the mean-field Curie temperature. Each point therefore represents the fraction of compounds simultaneously exceeding a given magnetic threshold and a minimum band gap. Moving towards the upper-right corner of each panel corresponds to increasingly restrictive selection criteria, leading to progressively smaller survival probabilities. 
To classify the magnets in our dataset we look at the magnon band structure and in particular at the presence or absence of soft magnons at determined Brillouin Zone points. Lack of instabilities implies that the ferromagnetic state is locally stable, while an instability at the $\Gamma$ point means that a compound is either ferrimagnetic or realizes unit cell antiferromagnetism. Soft magnons outside the $\Gamma$ point may indicate antiferromagnetism (zone boundary) or a non-commensurate magnetic ground state.
Among the compounds developing a unit cell magnetic moment, we identify 2441 compounds having incommensurate instabilities, 383 antiferromagnets, and 691 compounds being either stable ferromagnets (618) or possessing a soft $\Gamma$ mode (73). 
This classification allows us to distinguish compounds that are genuine ferromagnetic candidates from those expected to evolve towards a different magnetic ground state.

As one might expect, the probability of simultaneously finding a large band gap and strong magnetic properties (unit cell magnetic moment or transition temperature) decreases rapidly as both thresholds are increased, illustrating the scarcity of transparent magnetic materials with outstanding performance. 
This is particularly true when the transition temperature is considered, indicating that a large magnetic moment, when present, does not imply a large $T_c$.


\textit{Candidates analysis--.} Following the statistical screening, we identify the following compounds as promising transparent ferromagnetic candidates: KGdO$_2$, NaGdO$_2$, BeVF$_5$, VF$_3$, HVO$_2$, 
and two structurally related VFO phases (with orthorhombic and monoclinic space group respectively) as ferromagnets having a band gap close to or above 3 eV.
While KGdO$_2$ and NaGdO$_2$ already exceed this threshold at the PBE level, BeVF$_5$, VF$_3$, HVO$_2$,
and the 2 VFO structures have PBE gaps below 2 eV and were identified through the mBJ refinement described in the Methods section.
Our screening process also identifies quaternaries K$_2$GdErO$_4$, K$_2$GdHoO$_4$, K$_2$GdTmO$_4$, and Na$_2$GdHoO$_4$ as large gap ($\geq$ 3 eV) candidates, but with in-core $f$ states for the Er, Ho and Tm pseudopotentials (POTCARs) as per the initial plane-waves calculations. By including $f$ orbitals as valence, in-gap localized Ho, Tm and Er states appear close to the valence band maximum. Nevertheless, by repeating the plane-wave calculations with a Hubbard $U$ value of 6.0 eV on those sites, we find that a gap opens by pushing these $f$ states to the conduction bands of their respective compounds, which is consistent with respect to previous works on lanthanides materials~\cite{PhysRevMaterials.2.025001,Anders2022YF3HoF3}. No U is applied on Gd sites as they are already gapped. 

In the following analysis, only the majority spin is considered for the calculation of the exchange interaction. In the case of the aforementioned quaternaries, a minority spin also appears at Er, Ho and Tm sites, although neglected in this work.
The main electronic and magnetic properties are summarized in Table~\ref{tab:all_magnetic_materials}, while plots of their electronic band structures, density of states, exchange parameters and magnon spectra are given in the Supplemental Material~\cite{suppl}.
Our calculations for these compounds highlight (1) the presence of a sizeable magnetic moment, (2) the stability of a ferromagnetic ground state and (3) the presence of a wide electronic band-gap (close to or above 3 eV). We further stress that the latter could be potentially higher than the reported values in a realistic scenario, due to the known problem of its underestimation by GGA functionals.
We note, however, that a wide band gap is a necessary but not sufficient condition for optical transparency: localized $d$-$d$ (V$^{3+}$) and $f$-$f$ (Er$^{3+}$, Ho$^{3+}$, Tm$^{3+}$) transitions may still give rise to weak absorption in the visible range, whereas the $f$-$f$ transitions of Gd$^{3+}$ lie in the ultraviolet.

\begin{table*}[t]
\centering
\caption{Large-gap ferromagnetic candidates identified by the high-throughput screening. The table reports the space group, the distance to the convex hull $E_\mathrm{hull}$ (meV/atom), the PBE band gap (eV), the band gap obtained using the modified Becke-Johnson potential (mBJ) or DFT+$U$ (eV), the magnetic moment per formula unit $M_z$ ($\mu_B$), and Monte Carlo Curie temperatures (K) without and with spin-orbit coupling, $T_c$ (no SOC) and $T_c$ (w SOC), respectively. For the four Gd-containing $A_2$Gd$B$O$_4$ compounds ($A=\mathrm{K},\mathrm{Na}$; $B=\mathrm{Er},\mathrm{Ho},\mathrm{Tm}$), the reported PBE gaps were obtained with in-core $4f$ electrons for the $B$ element. When treated as valence, the reported gap stems from DFT+$U$ calculations rather than mBJ. All other reported values in the band-gap column correspond to mBJ calculations. For KGdO$_2$ and NaGdO$_2$, whose PBE gap already exceeds 3 eV, no mBJ or DFT+$U$ calculation was performed. A horizontal separator distinguishes the DFT+$U$ entries (below) from the mBJ results (above).}
\label{tab:all_magnetic_materials}
\begin{tabular}{lccccccc}
\hline
Material & Space group & $E_\mathrm{hull}$ & Gap PBE & Gap (mBJ/DFT+$U$) & $M_z$ & $T_c$ (no SOC) & $T_c$ (w SOC) \\
\hline
KGdO$_2$        & $R\bar{3}m$ (166) & 0  & 3.08 & --      & 7.03 & 197 & 67 \\
NaGdO$_2$       & $R\bar{3}m$ (166) & 14 & 3.13 & --      & 6.99 & 141 & 55 \\
BeVF$_5$        & $Imm2$ (44)       & 37 & 1.95 & 3.24   & 2.05 & 70  & 67 \\
VF$_3$          & $P6_322$ (182)    & 37 & 1.72 & 3.43   & 2.08 & 171 & 168 \\
HVO$_2$         & $R3m$ (160)       & 28 & 1.82 & 2.92   & 2.12 & 159 & 151 \\
VFO (I)         & $Pmmn$ (59)       & 23 & 1.70 & 3.13   & 2.11 & 140 & 135 \\
VFO (II)        & $P2_1/m$ (11)     & 28 & 1.74 & 2.99   & 2.12 & 123 & 120 \\
\hline
K$_2$GdErO$_4$  & $P2/m$ (10)       & 3  & 3.29 & 3.22  & 7.03 & 120 & 50 \\
K$_2$GdHoO$_4$  & $P2/m$ (10)       & 2  & 3.29 & 3.23  & 7.03 & 111 & 64 \\
K$_2$GdTmO$_4$  & $P2/m$ (10)       & 5  & 3.29 & 2.69  & 7.02 & 121 & 51 \\
Na$_2$GdHoO$_4$ & $P2/m$ (10)       & 11 & 3.38 & 3.29  & 6.98 & 102 & 36 \\
\hline
\end{tabular}
\end{table*}

\begin{figure*}[t]
\centering
\includegraphics[height=0.38\textwidth,trim=375 21 375 21,clip]{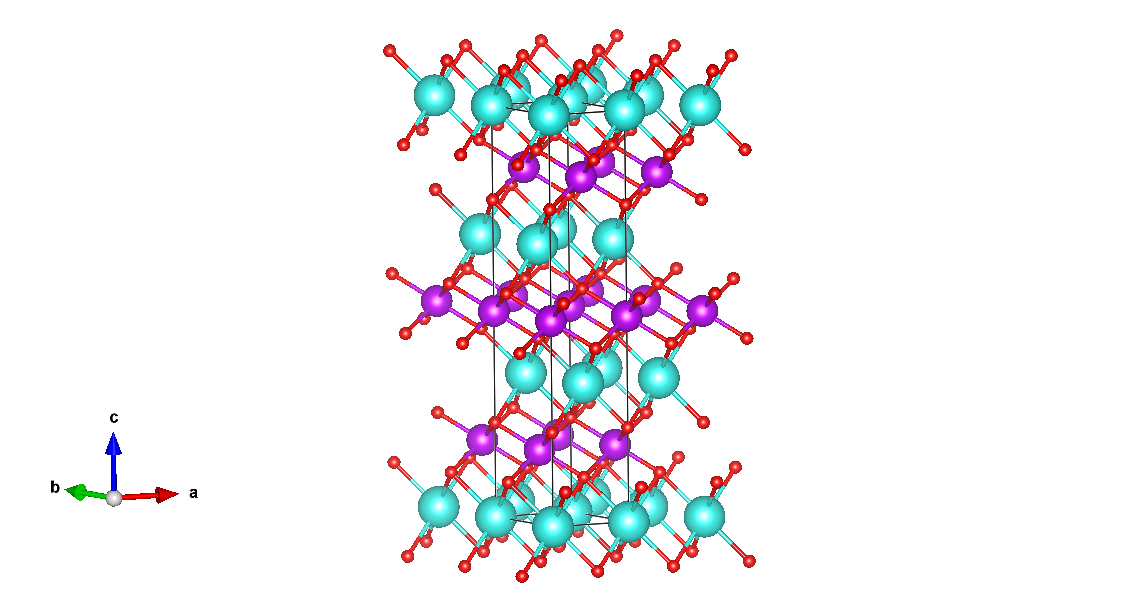}
\hspace{0.04\textwidth}
\includegraphics[height=0.38\textwidth]{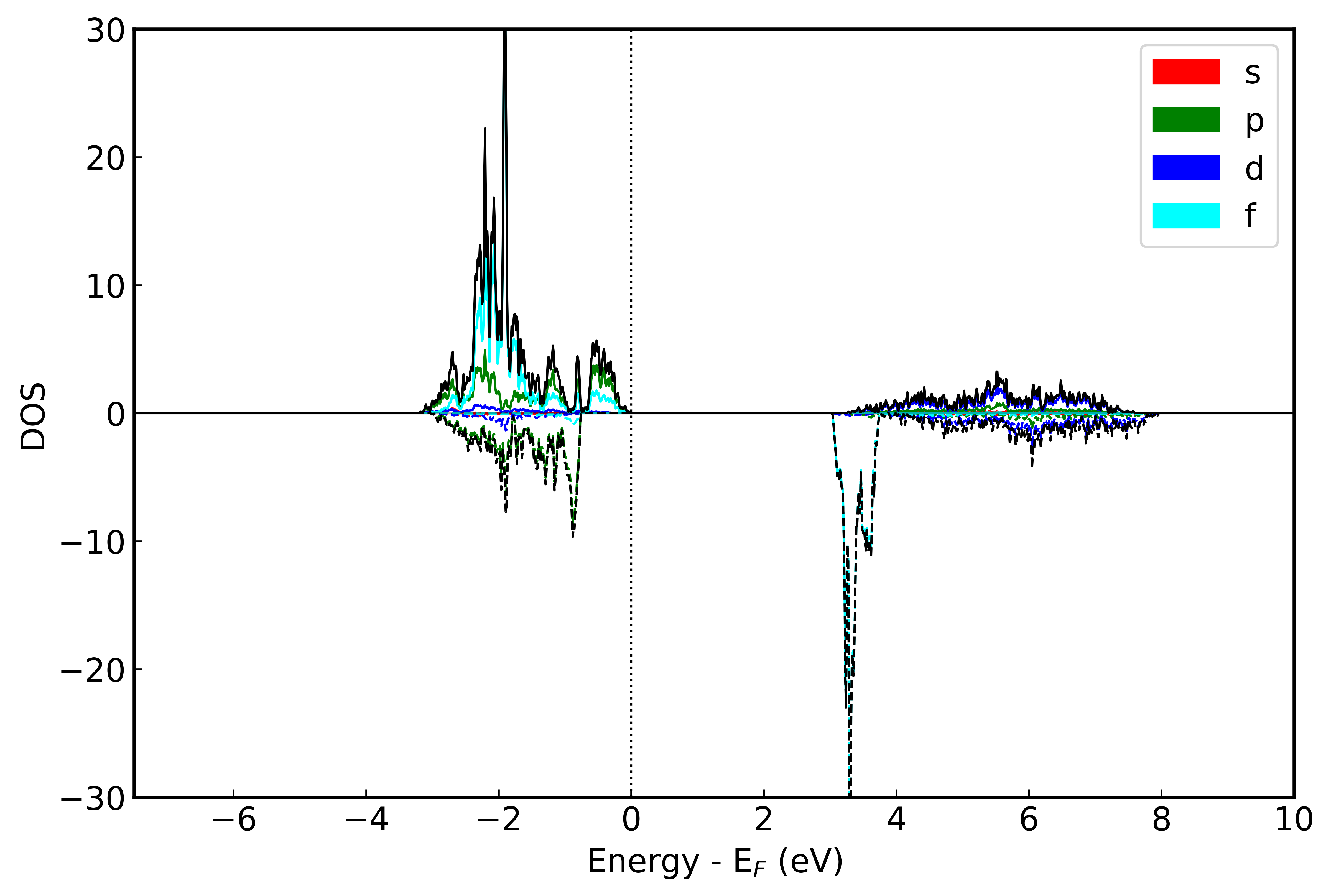}
\caption{Left: KGdO$_2$ $R\bar{3}m$ structure, $2\times2\times1$ supercell. K, Gd and O ions are represented in cyan, purple and red respectively. Right: orbital-projected density of states of KGdO$_2$. The valence-band maximum is characterized by mixed O $2p$-Gd $4f$ character, whereas the conduction-band minimum is dominated by localized Gd $4f$ states.}
\label{fig:KGdO2_structure}
\label{fig:band_dos_candidates}
\end{figure*}

KGdO$_2$ and NaGdO$_2$ in particular adopt the layered rhombohedral $\alpha$-NaFeO$_2$-type structure~\cite{Marquardt2006,Mackenzie_2017,PhysRevB.103.214445}, shown in the left panel of Fig.~\ref{fig:KGdO2_structure}. The quaternary compounds are ordered decorations of the same structure lying 2--11 meV/atom above the decomposition into the ternary end members, and are therefore best regarded as representatives of the corresponding solid solutions. The dilution of the Gd sublattice is consistent with the lower Curie temperatures of the quaternary compounds with respect to KGdO$_2$ and NaGdO$_2$.

The band structures of 
K$_2$GdErO$_4$, K$_2$GdHoO$_4$, and K$_2$GdTmO$_4$, reported in the Supplemental Material, have a relatively strong dependence on the way the minority spin channel is treated, but also exhibit features similar to those of KGdO$_2$ and NaGdO$_2$. Specifically, in absence of any DFT+U correction and with in-core $4f$ for Er, Ho and Tm pseudopotentials, a band gap of $\sim$ 3 eV with local Gd $4f$ spin-polarized orbitals at the conduction band minimum is observed. If in-valence $4f$ states are used for all the lanthanide elements, the gap is closed by the appearance of localized and spin polarized $4f$ states at the valence band maximum. As previously stated, the gap is once more opened if U = 6 eV on the $4f$ lanthanide orbitals. Detailed plots of this phenomenon are provided in the Supplementary file~\cite{suppl}.
Across all the Gd-based compounds, comparable band gaps related to a pronounced exchange splitting between majority- and minority-spin electronic states, O$2p$-Gd-$4f$ hybridization dominated valence bands and a conduction band minimum characterized by a localized and spin-polarized $4f$ state. 
These features are shown in the right panel of Fig.~\ref{fig:band_dos_candidates} for the case example of KGdO$_2$.

The large band gaps therefore arise from the combination of the ionic nature of these compounds and the localized character of the rare-earth electronic states. Unlike transition-metal ferromagnets, where partially occupied $d$ bands often lead to metallic behaviour, rare-earth $4f$ orbitals exhibit weak inter-site overlap and narrow bandwidths. Consequently, the magnetic moments can be strongly spin polarized without generating itinerant carriers. The occupied oxygen-derived valence states and the rare-earth-derived conduction states remain separated in energy, resulting in a coexistence of robust magnetism and optical transparency.

The coexistence of oxygen-derived and rare-earth-derived states at the valence-band edge provides direct evidence of finite $p$-$f$ hybridization. Although the hybridization remains relatively weak because of the localized character of the $4f$ orbitals, it establishes an electronic pathway through which oxygen ligands mediate magnetic interactions between neighbouring Gd ions. This picture is fully consistent with the short-range exchange interactions extracted from the Heisenberg model and with the nearly identical Gd-O-Gd geometries reported in Table~\ref{tab:exchange_geometry}, supporting oxygen-mediated superexchange as the dominant magnetic coupling mechanism.

At the same time, the conduction-band edge retains an almost purely localized Gd $4f$ character. Because these unoccupied states remain spatially confined and exhibit little inter-site overlap, they do not form dispersive electronic bands capable of producing itinerant carriers. Consequently, the materials preserve their wide electronic band gaps despite the presence of large local magnetic moments. This separation between hybridized valence states and localized $4f$ conduction states therefore provides a microscopic explanation for the coexistence of optical transparency and robust ferromagnetism.

The projected densities of states of NaGdO$_2$, K$_2$GdErO$_4$, K$_2$GdHoO$_4$, and K$_2$GdTmO$_4$, presented in the Supplemental Material, once the $4f$ states of Er, Ho and Tm are taken into account, closely resemble that of KGdO$_2$, confirming that the representative electronic structure shown in Fig.~\ref{fig:band_dos_candidates} is common throughout the identified family. Na$_2$GdHoO$_4$, also reported in the Supplemental Material, displays a slightly modified electronic structure near the band edges but remains a wide-gap magnetic insulator with the same overall characteristics.

\begin{figure}[htbp] \centering \includegraphics[width=0.48\textwidth]{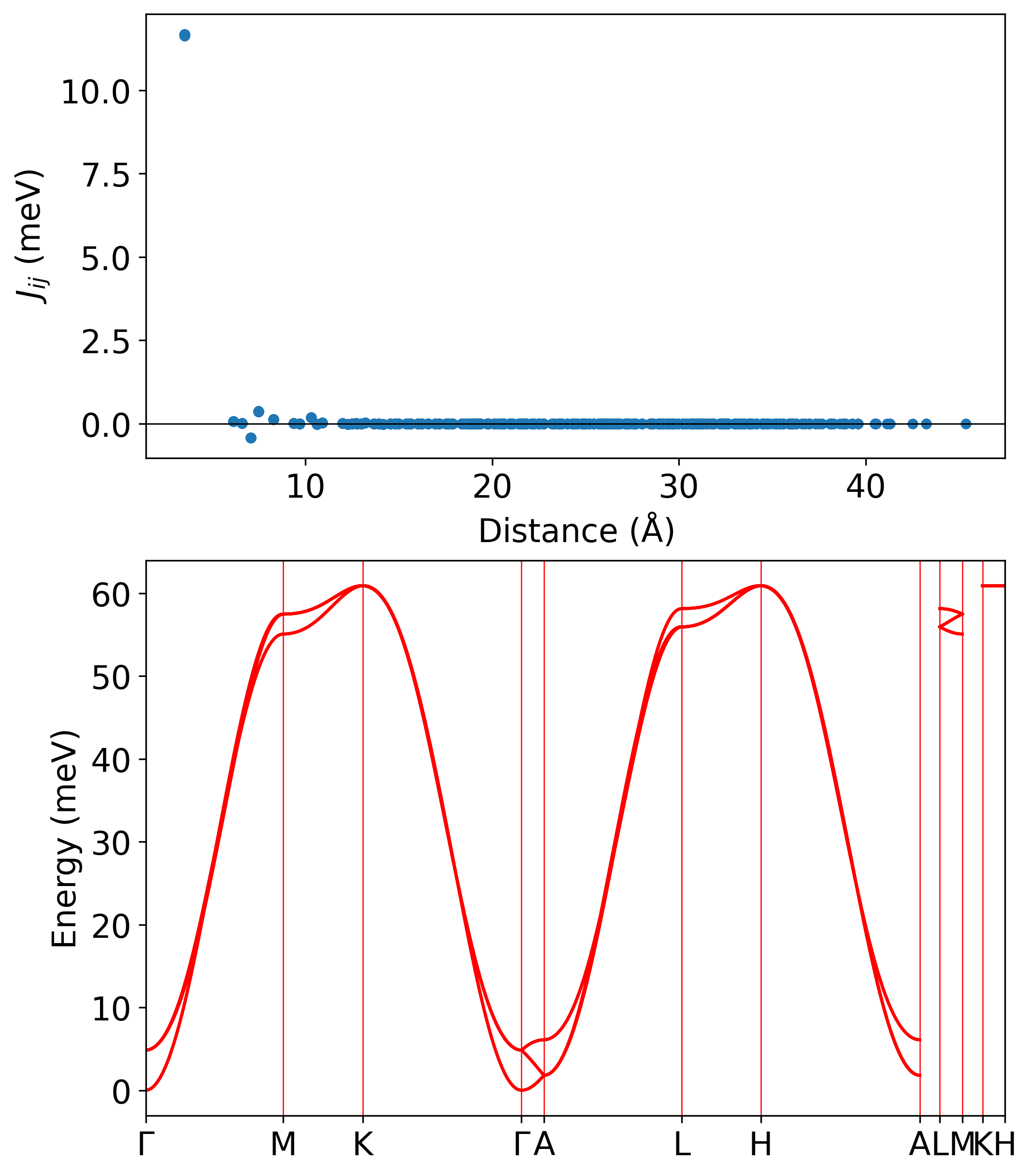}
\caption{Real-space exchange interactions and corresponding magnon dispersion of KGdO$_2$. The upper panel shows the distance dependence of the isotropic exchange parameters $J_{ij}$, while the lower panel displays the resulting magnon spectrum. The dominance of nearest-neighbour exchange interactions explains the close resemblance of the calculated dispersion to a nearest-neighbour Heisenberg ferromagnet. The absence of negative-energy magnon modes confirms the local stability of the ferromagnetic configuration.}
\label{fig:JvsR_magnons_candidates}
\end{figure}

The distance dependence of the isotropic exchange parameters is reported for the representative compound KGdO$_2$ in the upper panel of Fig.~\ref{fig:JvsR_magnons_candidates}. The corresponding exchange interactions for NaGdO$_2$, K$_2$GdErO$_4$, K$_2$GdHoO$_4$, K$_2$GdTmO$_4$, and Na$_2$GdHoO$_4$ are presented in the Supplemental Material and exhibit the same qualitative behaviour. For all compounds, the exchange interaction is dominated by the nearest-neighbour contribution, while interactions involving more distant magnetic sites rapidly decay in magnitude. This behaviour indicates that a minimal Heisenberg description based primarily on nearest-neighbour exchange could, if used, provide a reliable representation of the magnetic interactions and dynamics in these systems. 
Such a short-range exchange profile is consistent with the localized character of the rare-earth magnetic moments. We further stress that, for sake of simplicity, we do not presently consider the explicit effect of the ligands in our calculation of the exchange, although it may be considered to be relevant in a future work.  
In the case of the A$_2$GdBO$_4$ compounds, we also calculated the exchange in presence of a U correction (6 eV) on the $4f$ states of the B (Er, Ho and Tm) element. Despite being neglected for the explicit calculation of $J_{ij}$ (only Gd is considered), we find that the nearest-neighbour interaction $J_\text{nn}$ decreases from 18.42 to 8.77 meV in K$_2$GdErO$_4$, and from 19.61 to 9.15 meV in K$_2$GdTmO$_4$. In K$_2$GdHoO$_4$ there is a small reduction from 17.23 to 16.98 meV, while Na$_2$GdHoO$_4$ shows a marginal increase from 20.21 to 20.43 meV. In all cases, the nearest-neighbour term remains the dominant contribution to the exchange, confirming that the short-range character of the magnetic interactions is robust against the inclusion of the Hubbard correction on the $4f$ states.

\begin{table*}[t]
\centering
\caption{Structural parameters associated with the dominant magnetic exchange pathway. The table reports the nearest-neighbour magnetic atom-ligand bond length and the magnetic atom-ligand-magnetic atom bond angle extracted from the relaxed crystal structures. The horizontal separator distinguishes the four Gd-containing $A_2$Gd$B$O$_4$ compounds for which DFT+$U$ band gaps are reported in Table~\ref{tab:all_magnetic_materials}.}
\label{tab:exchange_geometry}
\begin{tabular}{lccc}
\hline
Material & Bond & $d_{\mathrm{A-X}}$ (\AA) & $\angle$A-X-A ($^\circ$) \\
\hline
KGdO$_2$        & Gd-O & 2.36 & 97.27 \\
NaGdO$_2$       & Gd-O & 2.34 & 96.23 \\
BeVF$_5$        & V-F  & 1.96 & 180.00 \\
VF$_3$          & V-F  & 1.99 & 136.09 \\
HVO$_2$         & V-O  & 2.11 & 94.85 \\
VFO (I)         & V-O  & 2.09 & 100.05 \\
VFO (II)        & V-O  & 2.02 & 100.80 \\
\hline
K$_2$GdErO$_4$  & Gd-O & 2.35 & 96.23 \\
K$_2$GdHoO$_4$  & Gd-O & 2.35 & 96.44 \\
K$_2$GdTmO$_4$  & Gd-O & 2.34 & 95.98 \\
Na$_2$GdHoO$_4$ & Gd-O & 2.33 & 95.38 \\
\hline
\end{tabular}
\end{table*}

To further characterize the microscopic origin of the exchange interaction, we analyze the local geometry of the dominant magnetic pathway. As summarized in Table~\ref{tab:exchange_geometry}, all Gd-based compounds display similar nearest-neighbour Gd-O-Gd configurations, with Gd-O bond lengths of approximately $2.3$-$2.4$~\AA{} and bond angles close to $95$-$97^\circ$. These structural similarities indicate that oxygen-mediated superexchange represents the dominant interaction mechanism between localized rare-earth moments.

The observed bond angles lie close to the $90^\circ$ regime described by the Goodenough-Kanamori-Anderson rules, where ligand-mediated exchange pathways can favour ferromagnetic coupling depending on orbital symmetry and hybridization. However, because rare-earth $4f$ states are substantially more localized than transition-metal $3d$ orbitals, the exchange mechanism cannot be interpreted solely within the conventional transition-metal oxide picture. Instead, the combination of localized moments, weak direct overlap, and oxygen-mediated coupling provides a natural explanation for the short-range ferromagnetic interactions extracted from the calculations.

The similarity of the exchange geometry across all six Gd-based compounds also explains their comparable magnetic behaviour. Small variations in Gd-O-Gd bond angles and bond distances modify the strength of the nearest-neighbour interaction and may contribute to the differences in calculated Curie temperatures, while preserving the same overall magnetic mechanism.

The corresponding magnon dispersions provide direct evidence for the stability of the ferromagnetic state assumed in the calculations. For the representative compound KGdO$_2$, the magnon frequencies remain positive throughout the Brillouin zone, with the acoustic mode approaching zero only at the $\Gamma$ point, as required by spin-rotational symmetry. The magnon dispersions of NaGdO$_2$, K$_2$GdErO$_4$, K$_2$GdHoO$_4$, K$_2$GdTmO$_4$, and Na$_2$GdHoO$_4$ are reported in the Supplemental Material~\cite{suppl}. The previously discussed effect of U-corrections at the exchange level in the K$_2$GdAO$_4$ compounds manifest as an eventual renormalisation of the magnon dispersion. 
Including spin-orbit effects in the KGdO$_2$ and NaGdO$_2$ cases, we observe a softening of the magnon spectrum around the $\Gamma$ point. 
We also recognize that as a consequence of their layered structure, as shown in Fig.~\ref{fig:JvsR_magnons_candidates}, the zone boundary Z mode is also softened, indicating that a competition with an AFM state is likely in those compounds. 
Measurements on KGdO$_2$ showed the $R\bar{3}m$ phase to be stable, although antiferromagnetism develops below 2 K~\cite{Dong2008}. 
Additionally, calculating the energies of both the ferromagnetic and an antiferromagnetic configuration (with FM layers but where the spin flips every two planes) at the DFT (VASP) level, using supercells (1x1x2), including the spin-orbit coupling and structural relaxation effects, reveals that FM and AFM are practically degenerate ($\Delta E < 1$~meV per formula unit). 
At the experimental level~\cite{Hashimoto2003}, NaGdO$_2$ has also been found to be an antiferromagnet with a critical temperature of 2.4 K. However, the experimental structure possesses also a different $I4_1/amd$ space group, as opposed to the $R\bar{3}m$ phase reported in this manuscript, which lies 14 meV/atom above this $I4_1/amd$ ground state.
This suggests that stabilizing a ferromagnetic phase in these systems is not a trivial task, although we ought to mention that surface cleavage has been successful in generating surface itinerant ferromagnetism in the related layered delafossite metals PdCoO$_2$ and PdCrO$_2$~\cite{Mazzola2018}. It would therefore be interesting to understand the behaviour of KGdO$_2$ and NaGdO$_2$ surfaces, specifically concerning the electronic band gap and the magnetic state, although this topic is not going to be addressed in the present work.
We also note that the experimental ordering temperatures are considerably lower than our Monte Carlo estimates. Besides the aforementioned FM-AFM competition, this large discrepancy reflects the known tendency of semilocal functionals to overestimate the exchange between localized $4f$ moments, as the unoccupied minority-spin $4f$ states lie too close to the gap edge. This illustrates a limitation of high-throughput DFT screening for rare-earth magnets.

Concerning K$_2$GdErO$_4$, K$_2$GdHoO$_4$, K$_2$GdTmO$_4$, and Na$_2$GdHoO$_4$, no unstable magnons or competing magnetic phases are encountered, either with or without Hubbard-U or spin-orbit corrections, which suggests that a FM configuration in these systems is locally stable. 
To the best of our knowledge, these quaternary compounds have not been reported experimentally.
The dominance of nearest-neighbour exchange explains the $\omega\sim|\mathbf{q}|^2$ magnon dispersion behaviour nearly up to zone boundary for all the Gd-based candidates and highlights the localized magnetic character of these rare-earth compounds. 
Importantly, upon including the spin-orbit coupling and for all the Gd-based materials, we find that while once again the nearest neighbour exchange dominates, at the same time its magnitude is quite smaller in comparison with the no-SOC case, which is also reflected on a spin-orbit softened magnon band structure~\cite{suppl}.
This reduction is unexpected for Gd$^{3+}$, an $S$-state ion, and the spin-orbit coupling does not significantly affect the band gap of these compounds. We therefore attribute it to the sensitivity of the computed exchange to the position and spectral weight of the $4f$ and O $2p$ states near the band edges, rather than to a physical anisotropy effect.

\begin{figure}[!t]
\raggedleft

\includegraphics[width=0.9934\columnwidth,trim=0 6 0 5,clip]{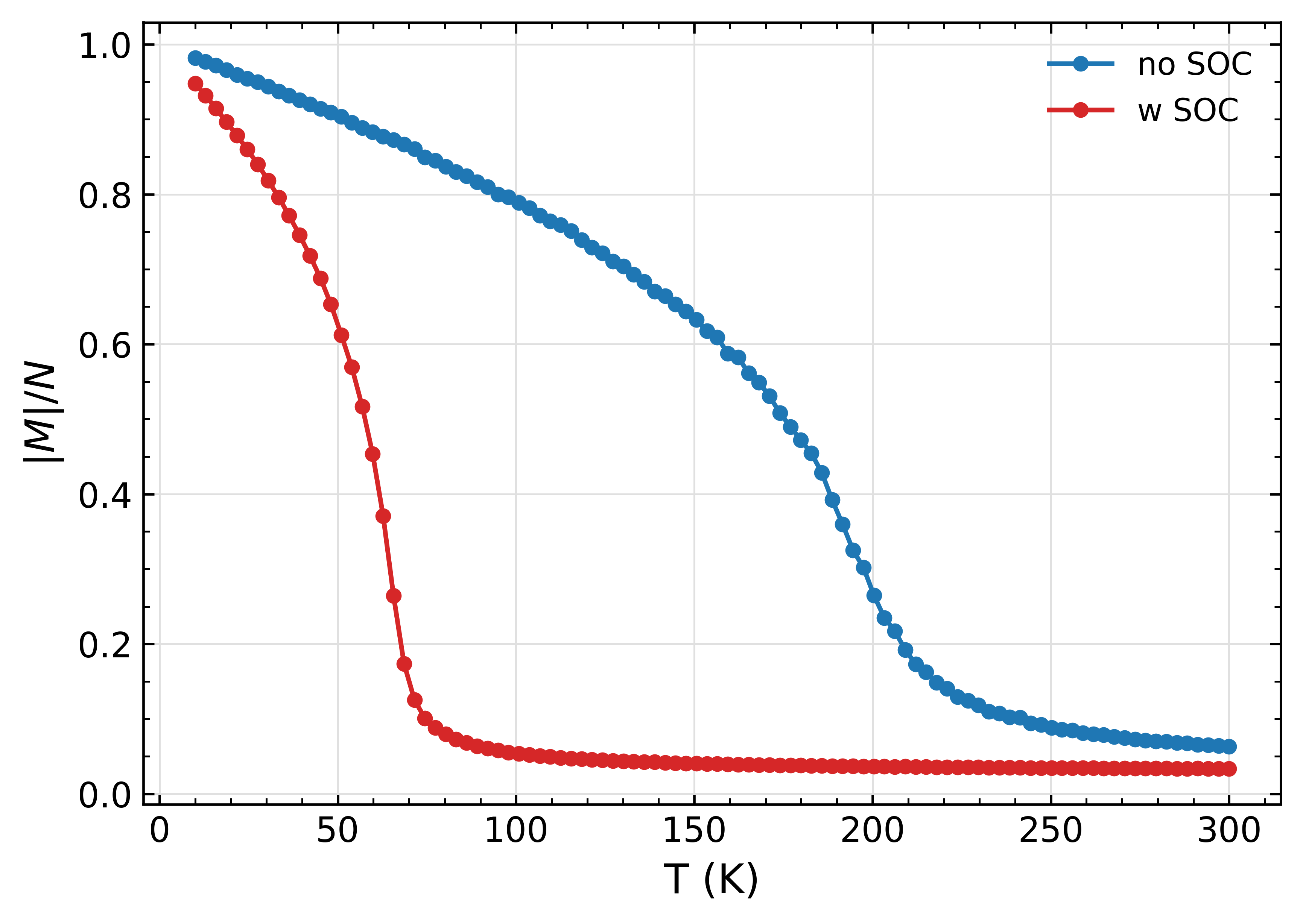}

\includegraphics[width=0.9943\columnwidth,trim=0 6 0 5,clip]{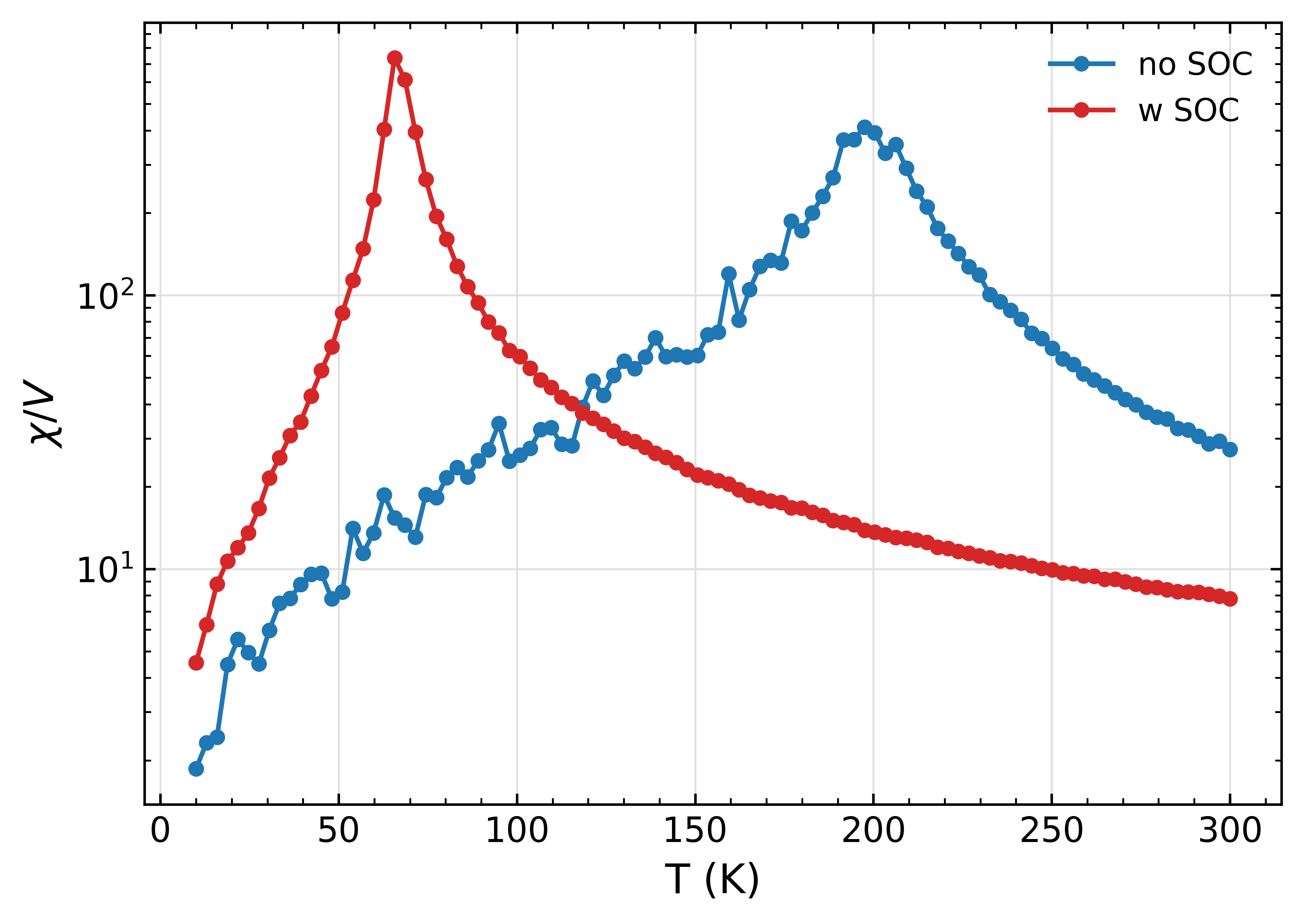}

\includegraphics[width=\columnwidth,trim=0 6 0 5,clip]{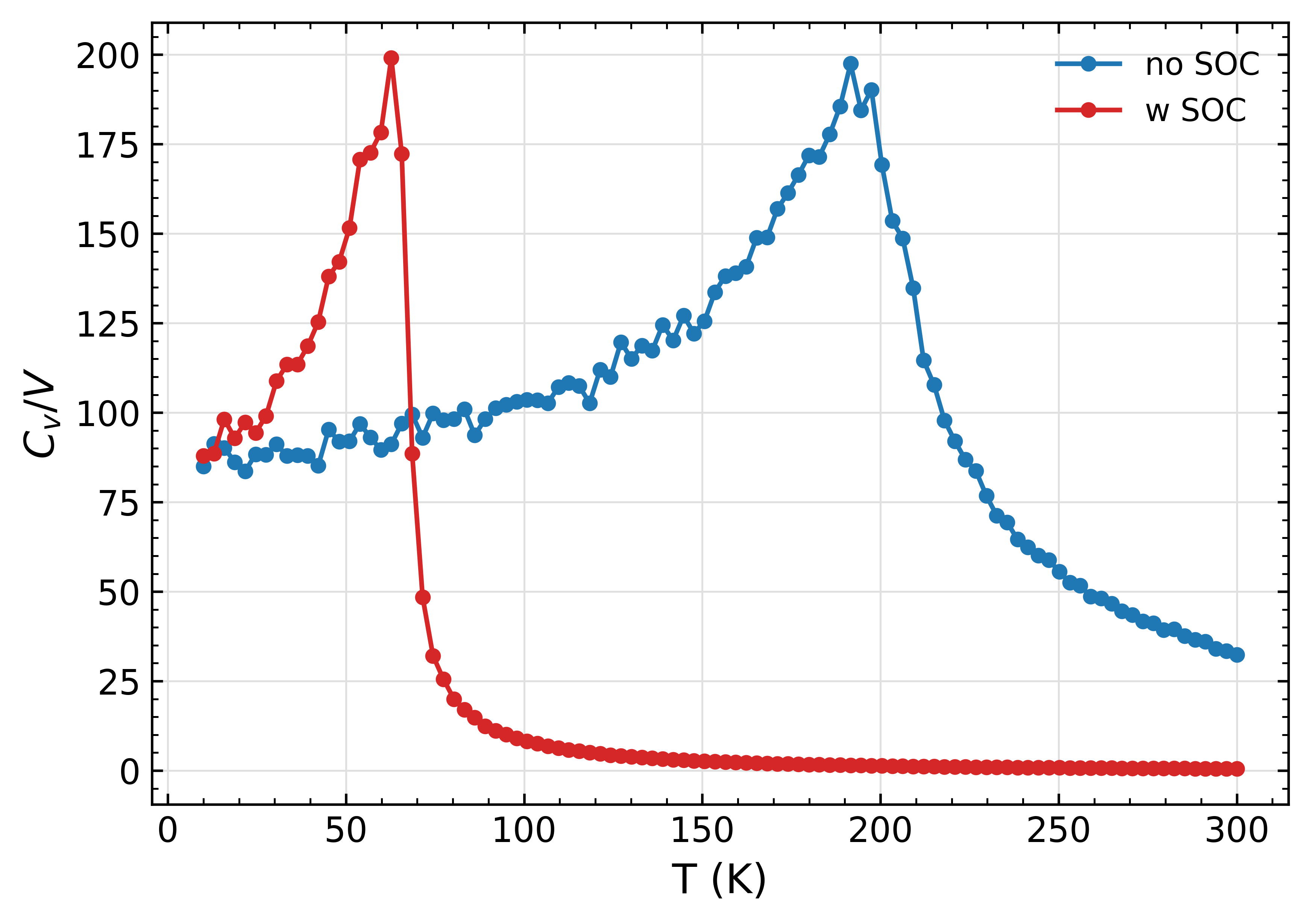}

\caption{Monte Carlo simulations of KGdO$_2$ based on the first-principles Heisenberg exchange parameters. The temperature dependence of the magnetization, magnetic susceptibility and specific heat are shown from top to bottom. The spin-orbit coupling strongly reduces the Curie temperature from a value of $\sim$ 200 K to about $\sim$ 67 K. The simulations were performed using a $10\times10\times10$ supercell.}
\label{fig:MC_KGdO2}
\end{figure}

The temperature dependence of the spin heat capacity, magnetization, and magnetic susceptibility of KGdO$_2$ with and without spin-orbit coupling is shown in Fig.~\ref{fig:MC_KGdO2}. 
In particular, the DMI and the anisotropic exchange tensor $J_{\mathrm{ani}}$ are generally much smaller than the isotropic exchange $J$ and are therefore neglected throughout the Monte Carlo simulations.
The corresponding peak in the magnetic susceptibility and the anomaly in the specific heat provide consistent signatures of the ferromagnetic-to-paramagnetic transition. Most importantly, it is shown how including the spin-orbit coupling strongly reduces the Curie temperature from approximately $200$ K to about 67 K. 
The corresponding curves (both with and without spin-orbit coupling) for NaGdO$_2$, K$_2$GdErO$_4$, K$_2$GdHoO$_4$, K$_2$GdTmO$_4$, and Na$_2$GdHoO$_4$ are reported in the Supplemental file and show a similarly strong SOC-induced $T_c$ reduction, as shown in Table~\ref{tab:all_magnetic_materials}. 
When considering the Hubbard $U$ correction (without spin-orbit) on the A$_2$GdBO$_4$ materials, we find that the effect on $T_c$ mirrors the trends observed for $J_\text{nn}$: the two compounds that exhibited the largest $J_\text{nn}$ reduction (K$_2$GdErO$_4$ and K$_2$GdTmO$_4$) also show a sizable suppression of $T_c$, while K$_2$GdHoO$_4$ and Na$_2$GdHoO$_4$, whose $J_\text{nn}$ was nearly unaffected by $U$, retain a comparatively higher $T_c$. Quantitatively, the inclusion of $U$ yields $T_c \approx 73$~K for K$_2$GdErO$_4$, $\approx 76$~K for K$_2$GdTmO$_4$, $\approx 115$~K for K$_2$GdHoO$_4$, and $\approx 99$~K for Na$_2$GdHoO$_4$. These values should be compared with the no-$U$ results in Table~\ref{tab:all_magnetic_materials}.

The rest of this manuscript is dedicated to the mBJ-identified BeVF$_5$, VF$_3$, HVO$_2$, 
and the orthorhombic and monoclinic VFO phases. Bond lengths and angles are reported in Table~\ref{tab:exchange_geometry}. With respect to the previous compounds, these also display a nearest neighbour M - B - M configuration - where M is the magnetic ion and B the ligand, either oxygen or fluorine - and with a short bond length. However, the M - B - M bond angles depart further from 90$^{\circ}$, ranging from $\sim$95$^{\circ}$ in HVO$_2$ to 136$^{\circ}$ in VF$_3$ and 180$^{\circ}$ in BeVF$_5$. The electronic density of states, magnetic exchange and magnon curves are reported in the Supplemental Material~\cite{suppl}.

Unlike the previously discussed rare-earth-based transparent ferromagnets the valence-band region is characterized by strong $p$-$d$ hybridization involving $2p$ states from either F or O ions and $3d$ orbitals from transition metal elements.
Although the $3d$ orbitals are more spatially extended than rare-earth $4f$ states, the insulating character is preserved due to the separation between the occupied and unoccupied electronic manifolds. The projected density of states confirms that the magnetic moments originate primarily from the partially occupied transition-metal $3d$ states, while oxygen states contribute through hybridization with the magnetic orbitals. 
Unlike the PBE set, the isotropic exchange is not restricted to the nearest neighbours shell and is weakly affected by the spin-orbit coupling, although the interaction vanishes with a cutoff distance smaller than 5 \AA~\cite{suppl}. 
Curves of the magnetization, heat capacity and susceptibility with and without the spin-orbit contribution are given in the Supplemental Material~\cite{suppl}, and like the previous compounds, the DMI and anisotropy tensor interactions are neglected.
Unlike the $f$-elements compounds, and as reported in Table~\ref{tab:all_magnetic_materials} the spin-orbit coupling does not strongly affect their Curie temperatures, which is a clear consequence of the small SOC effect on the exchange parameters. 
It is also worth mentioning that VF$_3$ has been experimentally shown to undergo a structural phase transition (from trigonal to monoclinic) at 120 K, with the onset of ferrimagnetism appearing at about 19 K~\cite{3gzm-yxfb}. Thus, the P6$_3$22 phase here considered is likely less thermodynamically stable in comparison. 
Likewise, the HVO$_2$ $R{3}m$ phase explored in this work behaves differently compared to what has been reported in Ref.~\cite{Kim2022}. In particular, Kim \textit{et al.}, relying on spectroscopic ellipsometry and Dynamical Mean Field Theory simulations, explore the metal-insulator transition in hydrogen-doped VO$_2$ and identify HVO$_2$ as an insulator with $Fdd2$ symmetry and where Mott-like and Peierls-like behaviours coexist. The compound we thus report is a competing phase. 
The two reported VFO configurations form layered ($Pmmn$) and non-layered ($P2_1/m$) structures. Their structural difference is reflected on the respective magnon spectrum, which shows much softer frequencies at the Z (0,0,1/2) point of the Brillouin zone in the $Pmmn$ phase. This indicates a possible competition with an antiferromagnetic state, where alternating planes have opposite magnetic moments. Whether the true ground state is FM or AFM may depend on modelling details such as the adoption of DFT+U or hybrid functionals~\cite{monolayer_Xu}, not adopted in this work, and on the spin-lattice interaction regulating lattice parameters and V-O bond angles and lengths.
We find a magnetic moment of $\sim$ 2 $\mu_B$ per formula unit, in agreement with the value calculated in Ref.~\cite{monolayer_Xu} (GGA+U, U = 4.8 eV) for the monolayer structure ($C_{1h}$ point group) derived from the orthorhombic $Pmmn$ phase. In particular, the VFO monolayer is multiferroic due to the simultaneous presence of ferromagnetism and inversion symmetry breaking. Our $T_c$ of $\sim$ 140 (135) K without (with) spin-orbit coupling is lower compared to the 215 K calculated in the monolayer case, a value that can moreover be raised to room-T under 4\% biaxial compression~\cite{monolayer_Xu}. However, the monolayer band gap (0.42 eV with PBE+U, 1.7 eV if the HSE06 functional is used) is considerably smaller with respect to the bulk gap encountered in this work. 
Finally, among the explored materials we also studied the layered GdBrO compound, which we do not include among the candidates. This presents a flat magnon band with vanishing energy along the $\Gamma\rightarrow{Z}$ line, indicating magnetically decoupled layers, which becomes unstable when the SOC is turned on, possibly leading to a competition between FM, AFM and disordered states. 
The competition with non-ferromagnetic configurations is further suggested by the fact that GdBrO shares the same structure of dysprosium oxyhalides, which have been found to be antiferromagnets ~\cite{PhysRevMaterials.8.074006,brooks2026}. For instance DyBrO orders AFM below a N\'eel temperature $T_N$ = 9.5 K. While in absence of spin-orbit we find no distinguishable ferromagnetic feature at the Monte Carlo simulations level for GdBrO, a Curie temperature of $\sim$ 30 K appears when the SOC is turned on. Nevertheless, due to the observed exchange and magnon bandwidth spin-orbit induced drops, it is likely that the FM states is destabilized once non-isotropic interactions and relaxation effects are taken into account. 


\section{Conclusion}

In this work, we have developed a high-throughput computational workflow to identify candidate transparent ferromagnetic materials by combining electronic band-gap screening with first-principles calculations of magnetic exchange interactions. Starting from 3600 magnetic compounds on or close to the convex hull of thermodynamic stability, we systematically evaluated the coexistence of insulating behaviour, stable ferromagnetic order, and elevated magnetic transition temperatures.

The screening process identified two sets of compounds as promising transparent ferromagnets.
The first one, characterized by a large PBE band gap, consists of KGdO$_2$, NaGdO$_2$, K$_2$GdErO$_4$, K$_2$GdHoO$_4$, K$_2$GdTmO$_4$ and Na$_2$GdHoO$_4$. These rare-earth oxides combine wide electronic band gaps with large localized $4f$ magnetic moments, avoiding the metallic behaviour commonly associated with conventional ferromagnets. The calculated exchange interactions and magnon dispersions demonstrate that the ferromagnetic configurations are locally stable and are dominated by short-range oxygen-mediated coupling between neighbouring magnetic ions. The similar structural environments across this family lead to a common microscopic mechanism based on localized rare-earth moments and ligand-mediated exchange. Nevertheless, ferromagnetism and antiferromagnetism compete in KGdO$_2$ and NaGdO$_2$ due to their layered crystal structure and the presence of more stable phases with different space group symmetries. Importantly, for all compounds in this set our calculations find that the inclusion of spin-orbit coupling noticeably reduces the exchange and the Curie temperature. Moreover, comparison with the available experimental data for KGdO$_2$ and NaGdO$_2$ indicates that the calculated ordering temperatures of this set are overestimated. We further note that the A$_2$GdBO$_4$ compounds exhibit a marked sensitivity to the treatment of the minority-spin $4f$ electrons of the B element: depending on whether these states are treated as core or valence electrons, and on whether a Hubbard $U$ correction is applied, the band gap, nearest-neighbour exchange, magnon dispersions, and Curie temperature all change appreciably. A definitive assessment of the ground state of these systems therefore remains an open question, calling for beyond-DFT approaches.

The second set where a large band gap was obtained through refined mBJ calculations contains BeVF$_5$, VF$_3$, HVO$_2$, 
and two VFO phases. Unlike the first one, it is dominated by $p-d$ hybridization and the spin-orbit does not significantly affect the ferromagnetic $T_c$. However, we find that most of these compounds have competing structural and/or magnetic phases. 

Overall, this work establishes a systematic route for discovering intrinsically magnetic wide-gap materials and reveals several chemically distinct families of potential transparent ferromagnets. Future works including beyond-DFT electronic-structure methods, optical property calculations, and experimental synthesis will be necessary to further assess these compounds and their applicability.

\section{Acknowledgements}

The authors acknowledge the support from a collaboration between the Kavli Foundation, Klaus Tschira Stiftung, and Kevin Wells, as part of the SuperC collaboration, and by the Simons Foundation through the Collaboration on New Frontiers in Superconductivity (Grant No. SFI-MPS-NFS-00006741-10). The authors gratefully acknowledge the computing time made available to them on the high-performance computers Noctua and Otus at the NHR Center Paderborn Center for Parallel Computing (PC2). The authors gratefully acknowledge the scientific support and HPC resources provided by the Erlangen National High Performance Computing Center (NHR@FAU) of the Friedrich-Alexander-Universität Erlangen-Nürnberg (FAU) under the NHR project k114eb. Part of the calculations were performed on the HPC cluster Elysium of the Ruhr University Bochum, subsidised by the DFG (INST 213/1055-1).

\section{Data availability}

The crystal structures and electronic properties used as the starting point of this work are openly available in the Alexandria database at \url{https://alexandria.icams.rub.de}~\cite{Cavignac_2026}. The exchange parameters, magnon spectra, and Monte Carlo results of the candidate compounds are given in the Supplemental Material~\cite{suppl}.

\bibliographystyle{apsrev4-2}
\bibliography{biblio}

@misc{suppl,
  note   = {See Supplemental Material at [URL will be inserted by publisher] for the crystal structures, electronic band structures, densities of states, exchange parameters, magnon spectra, and Monte Carlo results of all candidates},
}

@article{Cavignac_2026,
doi = {10.1088/2515-7639/ae6620},
url = {https://doi.org/10.1088/2515-7639/ae6620},
year = {2026},
month = {may},
publisher = {IOP Publishing},
volume = {9},
number = {2},
pages = {025014},
author = {Cavignac, ThÃ©o and Schmidt, Jonathan and De Breuck, Pierre-Paul and Loew, Antoine and Cerqueira, Tiago F T and Wang, Hai-Chen and Bochkarev, Anton and Lysogorskiy, Yury and Romero, Aldo H and Drautz, Ralf and Botti, Silvana and Marques, Miguel A L},
title = {AI-Driven expansion and application of the Alexandria database},
journal = {Journal of Physics: Materials}
}

@article{PhysRevLett.77.3865,
  title = {Generalized Gradient Approximation Made Simple},
  author = {Perdew, John P. and Burke, Kieron and Ernzerhof, Matthias},
  journal = {Phys. Rev. Lett.},
  volume = {77},
  issue = {18},
  pages = {3865--3868},
  numpages = {0},
  year = {1996},
  month = {Oct},
  publisher = {American Physical Society},
  doi = {10.1103/PhysRevLett.77.3865},
  url = {https://link.aps.org/doi/10.1103/PhysRevLett.77.3865}
}

@article{PhysRevB.47.558,
  title = {Ab initio molecular dynamics for liquid metals},
  author = {Kresse, G. and Hafner, J.},
  journal = {Phys. Rev. B},
  volume = {47},
  issue = {1},
  pages = {558(R)--561(R)},
  numpages = {0},
  year = {1993},
  month = {Jan},
  publisher = {American Physical Society},
  doi = {10.1103/PhysRevB.47.558},
  url = {https://link.aps.org/doi/10.1103/PhysRevB.47.558}
}

@article{PhysRevB.54.11169,
  title = {Efficient iterative schemes for ab initio total-energy calculations using a plane-wave basis set},
  author = {Kresse, G. and Furthm\"uller, J.},
  journal = {Phys. Rev. B},
  volume = {54},
  issue = {16},
  pages = {11169--11186},
  numpages = {0},
  year = {1996},
  month = {Oct},
  publisher = {American Physical Society},
  doi = {10.1103/PhysRevB.54.11169},
  url = {https://link.aps.org/doi/10.1103/PhysRevB.54.11169}
}

@article{PhysRevB.59.1758,
  title = {From ultrasoft pseudopotentials to the projector augmented-wave method},
  author = {Kresse, G. and Joubert, D.},
  journal = {Phys. Rev. B},
  volume = {59},
  issue = {3},
  pages = {1758--1775},
  numpages = {0},
  year = {1999},
  month = {Jan},
  publisher = {American Physical Society},
  doi = {10.1103/PhysRevB.59.1758},
  url = {https://link.aps.org/doi/10.1103/PhysRevB.59.1758}
}

@article{Soler_2002,
doi = {10.1088/0953-8984/14/11/302},
url = {https://doi.org/10.1088/0953-8984/14/11/302},
year = {2002},
month = {mar},
publisher = {},
volume = {14},
number = {11},
pages = {2745},
author = {Josè M Soler and Emilio Artacho and Julian D Gale and Alberto GarcÃ­a and Javier Junquera and Pablo Ordejon and Daniel SÃ¡nchez-Portal},
title = {The SIESTA method for ab initio order-N
materials simulation},
journal = {Journal of Physics: Condensed Matter}
}

@article{garcia2020siesta,
  author  = {Garc{\'i}a, Alberto and Papior, Nick and Akhtar, Arsalan and
             Artacho, Emilio and Blum, Volker and Bosoni, Emanuele and
             Brandimarte, Pedro and Brandbyge, Mads and Cerd{\'a}, J. I. and
             Corsetti, Fabiano and Cuadrado, Ram{\'o}n and Dikan, Vladimir and
             Ferrer, Jaime and Gale, Julian and
             Garc{\'i}a-Fern{\'a}ndez, Pablo and
             Garc{\'i}a-Su{\'a}rez, V. M. and Garc{\'i}a, Sandra and
             Huhs, Georg and Illera, Sergio and Koryt{\'a}r, Richard and
             Koval, Peter and Lebedeva, Irina and Lin, Lin and
             L{\'o}pez-Tarifa, Pablo and Mayo, Sara G. and Mohr, Stephan and
             Ordej{\'o}n, Pablo and Postnikov, Andrei and Pouillon, Yann and
             Pruneda, Miguel and Robles, Roberto and
             S{\'a}nchez-Portal, Daniel and Soler, Jose M. and Ullah, Rafi and
             Yu, Victor Wen-zhe and Junquera, Javier},
  title   = {Siesta: Recent developments and applications},
  journal = {The Journal of Chemical Physics},
  volume  = {152},
  number  = {20},
  pages   = {204108},
  year    = {2020},
  doi     = {10.1063/5.0005077}
}

@article{10.1021/acs.chemrev.3c00139,
    author = {Won, Daeyeon and Bang, Junhyuk and Choi, Seok Hwan and Pyun, Kyung Rok and Jeong, Seongmin and Lee, Youngseok and Ko, Seung Hwan},
    title = {Transparent
Electronics for Wearable Electronics Application},
    journal = {Chemical Reviews},
    volume = {123},
    number = {16},
    pages = {9982-10078},
    year = {2023},
    month = {08},
    issn = {0009-2665},
    doi = {10.1021/acs.chemrev.3c00139},
    url = {https://doi.org/10.1021/acs.chemrev.3c00139},
    eprint = {https://pubs.acs.org/chreay/article-pdf/123/16/9982/3952142/cr3c00139.pdf},
}

@Article{ma5040661,
AUTHOR = {Stadler, Andreas},
TITLE = {Transparent Conducting Oxides-An Up-To-Date Overview},
JOURNAL = {Materials},
VOLUME = {5},
YEAR = {2012},
NUMBER = {4},
PAGES = {661--683},
URL = {https://www.mdpi.com/1996-1944/5/4/661},
PubMedID = {28817002},
ISSN = {1996-1944},
DOI = {10.3390/ma5040661}
}

@article{https://doi.org/10.1002/advs.202505133,
author = {Nair, Nitheesh M. and Zumeit, Ayoub and Dahiya, Ravinder},
title = {Transparent and Transient Flexible Electronics},
journal = {Advanced Science},
volume = {12},
number = {31},
pages = {e05133},
doi = {https://doi.org/10.1002/advs.202505133},
url = {https://advanced.onlinelibrary.wiley.com/doi/abs/10.1002/advs.202505133},
eprint = {https://advanced.onlinelibrary.wiley.com/doi/pdf/10.1002/advs.202505133},
year = {2025}
}

@article{Ming2022TransparentNanoceramics,
  author  = {Ming, W. and Jiang, Z. and Luo, G. and Xu, Y. and He, W. and Xie, Z. and Shen, D. and Li, L.},
  title   = {Progress in Transparent Nano-Ceramics and Their Potential Applications},
  journal = {Nanomaterials},
  year    = {2022},
  volume  = {12},
  number  = {9},
  pages   = {1491},
  month   = apr,
  doi     = {10.3390/nano12091491},
  pmid    = {35564200},
  pmcid   = {PMC9099613}
}

@article{BHARDWAJ2025416596,
title = {Harnessing the duality of magnetism and conductivity: A review of oxide based dilute magnetic semiconductors},
journal = {Physica B: Condensed Matter},
volume = {696},
pages = {416596},
year = {2025},
issn = {0921-4526},
doi = {https://doi.org/10.1016/j.physb.2024.416596},
url = {https://www.sciencedirect.com/science/article/pii/S0921452624009372},
author = {Pankaj Bhardwaj and Jarnail Singh and Vikram Verma and Ravi Kumar}
}

@article{FUKUMURA200462,
title = {Exploration of oxide-based diluted magnetic semiconductors toward transparent spintronics},
journal = {Applied Surface Science},
volume = {223},
number = {1},
pages = {62-67},
year = {2004},
note = {Proceedings of the Second Japan-US Workshop on Combinatorial Materials Science and Technology},
issn = {0169-4332},
doi = {https://doi.org/10.1016/S0169-4332(03)00898-5},
url = {https://www.sciencedirect.com/science/article/pii/S0169433203008985},
author = {T Fukumura and Y Yamada and H Toyosaki and T Hasegawa and H Koinuma and M Kawasaki}
}

@Article{Wolfe1970,
author={Wolfe, R.
and Kurtzig, A. J.
and LeCraw, R. C.},
title={Room‐Temperature Ferromagnetic Materials Transparent in the Visible},
journal={Journal of Applied Physics},
year={1970},
month={Mar},
day={01},
volume={41},
number={3},
pages={1218-1224},
issn={0021-8979},
doi={10.1063/1.1658881},
url={https://doi.org/10.1063/1.1658881}
}

@article{PhysRevB.107.214433,
  title = {Observation of $c$-axis magnetization at low temperatures in the weak ferromagnet $\mathrm{Fe}{\mathrm{BO}}_{3}$ reveals a spin-reorientation transition},
  author = {Franklin, J. and Pfund, J. and Bedard, J. and Zhang, W. and Halasyamani, P. Shiv and Jain, M. and Sochnikov, I.},
  journal = {Phys. Rev. B},
  volume = {107},
  issue = {21},
  pages = {214433},
  numpages = {7},
  year = {2023},
  month = {Jun},
  publisher = {American Physical Society},
  doi = {10.1103/PhysRevB.107.214433},
  url = {https://link.aps.org/doi/10.1103/PhysRevB.107.214433}
}

@Article{Dmitrienko2014,
author={Dmitrienko, V. E.
and Ovchinnikova, E. N.
and Collins, S. P.
and Nisbet, G.
and Beutier, G.
and Kvashnin, Y. O.
and Mazurenko, V. V.
and Lichtenstein, A. I.
and Katsnelson, M. I.},
title={Measuring the Dzyaloshinskii--Moriya interaction in a weak ferromagnet},
journal={Nature Physics},
year={2014},
month={Mar},
day={01},
volume={10},
number={3},
pages={202-206},
issn={1745-2481},
doi={10.1038/nphys2859},
url={https://doi.org/10.1038/nphys2859}
}

@Article{Kobayashi2016,
author={Kobayashi, Nobukiyo
and Masumoto, Hiroshi
and Takahashi, Saburo
and Maekawa, Sadamichi},
title={Optically Transparent Ferromagnetic Nanogranular Films with Tunable Transmittance},
journal={Scientific Reports},
year={2016},
month={Sep},
day={28},
volume={6},
number={1},
pages={34227},
issn={2045-2322},
doi={10.1038/srep34227},
url={https://doi.org/10.1038/srep34227}
}

@article{YAZDI20112531,
title = {Transparent magnetic oxide thin films of Fe3O4 on glass},
journal = {Thin Solid Films},
volume = {519},
number = {8},
pages = {2531-2533},
year = {2011},
issn = {0040-6090},
doi = {https://doi.org/10.1016/j.tsf.2010.12.003},
url = {https://www.sciencedirect.com/science/article/pii/S0040609010015981},
author = {M. Baghaie Yazdi and M.-L. Goyallon and T. Bitsch and A. Kastner and M. Schlott and L. Alff}
}

@article{
doi:10.1126/science.257.5067.219,
author = {Ronald F. Ziolo  and Emmanuel P. Giannelis  and Bernard A. Weinstein  and Michael P. O'Horo  and Bishwanath N. Ganguly  and Vivek Mehrotra  and Michael W. Russell  and Donald R. Huffman },
title = {Matrix-Mediated Synthesis of Nanocrystalline \&\#x3b3;-Fe<sub>2</sub>O<sub>3</sub>: A New Optically Transparent Magnetic Material},
journal = {Science},
volume = {257},
number = {5067},
pages = {219-223},
year = {1992},
doi = {10.1126/science.257.5067.219},
URL = {https://www.science.org/doi/abs/10.1126/science.257.5067.219},
eprint = {https://www.science.org/doi/pdf/10.1126/science.257.5067.219}}

@Article{Ohkoshi2015,
author={Ohkoshi, Shin-ichi
and Namai, Asuka
and Imoto, Kenta
and Yoshikiyo, Marie
and Tarora, Waka
and Nakagawa, Kosuke
and Komine, Masaya
and Miyamoto, Yasuto
and Nasu, Tomomichi
and Oka, Syunsuke
and Tokoro, Hiroko},
title={Nanometer-size hard magnetic ferrite exhibiting high optical-transparency and nonlinear optical-magnetoelectric effect},
journal={Scientific Reports},
year={2015},
month={Oct},
day={06},
volume={5},
number={1},
pages={14414},
issn={2045-2322},
doi={10.1038/srep14414},
url={https://doi.org/10.1038/srep14414}
}

@article{KANAMORI195987,
title = {Superexchange interaction and symmetry properties of electron orbitals},
journal = {Journal of Physics and Chemistry of Solids},
volume = {10},
number = {2},
pages = {87-98},
year = {1959},
issn = {0022-3697},
doi = {https://doi.org/10.1016/0022-3697(59)90061-7},
url = {https://www.sciencedirect.com/science/article/pii/0022369759900617},
author = {Junjiro Kanamori}
}

@article{Goodenough1955,
  author  = {Goodenough, John B.},
  title   = {Theory of the Role of Covalence in the Perovskite-Type Manganites},
  journal = {Physical Review},
  volume  = {100},
  number  = {2},
  pages   = {564--573},
  year    = {1955},
  month   = oct,
  doi     = {10.1103/PhysRev.100.564}
}

@article{RevModPhys.82.1633,
  title = {First-principles theory of dilute magnetic semiconductors},
  author = {Sato, K. and Bergqvist, L. and Kudrnovsk\'y, J. and Dederichs, P. H. and Eriksson, O. and Turek, I. and Sanyal, B. and Bouzerar, G. and Katayama-Yoshida, H. and Dinh, V. A. and Fukushima, T. and Kizaki, H. and Zeller, R.},
  journal = {Rev. Mod. Phys.},
  volume = {82},
  issue = {2},
  pages = {1633--1690},
  numpages = {0},
  year = {2010},
  month = {May},
  publisher = {American Physical Society},
  doi = {10.1103/RevModPhys.82.1633},
  url = {https://link.aps.org/doi/10.1103/RevModPhys.82.1633}
}

@Article{Pearton2003,
author={Pearton, S. J.
and Abernathy, C. R.
and Overberg, M. E.
and Thaler, G. T.
and Norton, D. P.
and Theodoropoulou, N.
and Hebard, A. F.
and Park, Y. D.
and Ren, F.
and Kim, J.
and Boatner, L. A.},
title={Wide band gap ferromagnetic semiconductors and oxides},
journal={Journal of Applied Physics},
year={2003},
month={Jan},
day={01},
volume={93},
number={1},
pages={1-13},
issn={0021-8979},
doi={10.1063/1.1517164},
url={https://doi.org/10.1063/1.1517164}
}

@Article{He2021,
author={He, Xu
and Helbig, Nicole
and Verstraete, Matthieu J.
and Bousquet, Eric},
title={TB2J: A python package for computing magnetic interaction parameters},
journal={Computer Physics Communications},
year={2021},
month={Jul},
day={01},
volume={264},
pages={107938},
issn={0010-4655},
url={https://www.sciencedirect.com/science/article/pii/S0010465521000679}
}

@Article{Tellez-Mora2024,
author={Tellez-Mora, Andres
and He, Xu
and Bousquet, Eric
and Wirtz, Ludger
and Romero, Aldo H.},
title={Systematic determination of a material's magnetic ground state from first principles},
journal={npj Computational Materials},
year={2024},
month={Jan},
day={23},
volume={10},
number={1},
pages={20},
issn={2057-3960},
doi={10.1038/s41524-024-01202-z},
url={https://doi.org/10.1038/s41524-024-01202-z}
}

@article{Ebert_2011,
doi = {10.1088/0034-4885/74/9/096501},
url = {https://doi.org/10.1088/0034-4885/74/9/096501},
year = {2011},
month = {aug},
publisher = {},
volume = {74},
number = {9},
pages = {096501},
author = {Ebert, H and KÃ¶dderitzsch, D and MinÃ¡r, J},
title = {Calculating condensed matter properties using the KKR-Green's function methodârecent developments and applications},
journal = {Reports on Progress in Physics}
}

@Article{Liechtenstein1987,
author={Liechtenstein, A. I.
and Katsnelson, M. I.
and Antropov, V. P.
and Gubanov, V. A.},
title={Local spin density functional approach to the theory of exchange interactions in ferromagnetic metals and alloys},
journal={Journal of Magnetism and Magnetic Materials},
year={1987},
month={May},
day={01},
volume={67},
number={1},
pages={65-74},
issn={0304-8853},
url={https://www.sciencedirect.com/science/article/pii/0304885387907219}
}

@article{PhysRevLett.102.226401,
  title = {Accurate Band Gaps of Semiconductors and Insulators with a Semilocal Exchange-Correlation Potential},
  author = {Tran, Fabien and Blaha, Peter},
  journal = {Phys. Rev. Lett.},
  volume = {102},
  issue = {22},
  pages = {226401},
  numpages = {4},
  year = {2009},
  month = {Jun},
  publisher = {American Physical Society},
  doi = {10.1103/PhysRevLett.102.226401},
  url = {https://link.aps.org/doi/10.1103/PhysRevLett.102.226401}
}

@Article{Hashimoto2003,
author={Hashimoto, Yuta
and Wakeshima, Makoto
and Hinatsu, Yukio},
title={Magnetic properties of ternary sodium oxides NaLnO2 (Ln=rare earths)},
journal={Journal of Solid State Chemistry},
year={2003},
month={Nov},
day={15},
volume={176},
number={1},
pages={266-272},
issn={0022-4596},
url={https://www.sciencedirect.com/science/article/pii/S0022459603004262}
}

@Article{Dong2008,
author={Dong, Bin
and Doi, Yoshihiro
and Hinatsu, Yukio},
title={Structure and magnetic properties of ternary potassium lanthanide oxides {KLnO$_2$} ({Ln}={Y}, {Nd}, {Sm}--{Lu})},
journal={Journal of Alloys and Compounds},
year={2008},
month={Apr},
day={03},
volume={453},
number={1},
pages={282-287},
issn={0925-8388},
url={https://www.sciencedirect.com/science/article/pii/S0925838806018846}
}

@article{3gzm-yxfb,
  title = {Orbital and magnetic ordering in the weak ferromagnet vanadium trifluoride ${\mathrm{VF}}_{3}$},
  author = {Kremer, Reinhard K. and Kraus, Florian and Woidy, Patrick and N\'enert, Gwilherm and Drahten, Christina and Ouladdiaf, Bachir},
  journal = {Phys. Rev. B},
  volume = {113},
  issue = {5},
  pages = {054442},
  numpages = {10},
  year = {2026},
  month = {Feb},
  publisher = {American Physical Society},
  doi = {10.1103/3gzm-yxfb},
  url = {https://link.aps.org/doi/10.1103/3gzm-yxfb}
}

@Article{Kim2022,
author={Kim, Soyeun
and Backes, Steffen
and Yoon, Hyojin
and Kim, Woojin
and Sohn, Changhee
and Son, Junwoo
and Biermann, Silke
and Noh, Tae Won
and Park, Se Young},
title={Orbital-selective Mott and Peierls transition in HxVO2},
journal={npj Quantum Materials},
year={2022},
month={Sep},
day={23},
volume={7},
number={1},
pages={95},
issn={2397-4648},
doi={10.1038/s41535-022-00505-y},
url={https://doi.org/10.1038/s41535-022-00505-y}
}

@article{monolayer_Xu,
    author = {Xu, Shaowen and Jia, Fanhao and Zhao, Guodong and Wu, Wei and Ren, Wei},
    title = {A two-dimensional ferroelectric ferromagnetic half semiconductor in a VOF monolayer},
    journal = {Journal of Materials Chemistry C},
    volume = {9},
    number = {29},
    pages = {9130-9136},
    year = {2021},
    month = {08},
    issn = {2050-7526},
    doi = {10.1039/d1tc02238e},
    url = {https://doi.org/10.1039/d1tc02238e},
    eprint = {https://pubs.rsc.org/tc/article-pdf/9/29/9130/8265422/d1tc02238e.pdf},
}

@article{PhysRevMaterials.8.074006,
  title = {Magnetic properties of van der Waals layered single crystals DyOBr and SmOCl},
  author = {Pan, Feihao and Xu, Daye and Sun, Songnan and Huang, Jiale and Shang, Chenglin and Shi, Bingxian and Gui, Xuejuan and Qin, Jianfei and Wang, Hongliang and Hao, Lijie and Wang, Jinchen and Liu, Juanjuan and Zhang, Hongxia and Cheng, Peng},
  journal = {Phys. Rev. Mater.},
  volume = {8},
  issue = {7},
  pages = {074006},
  numpages = {6},
  year = {2024},
  month = {Jul},
  publisher = {American Physical Society},
  doi = {10.1103/PhysRevMaterials.8.074006},
  url = {https://link.aps.org/doi/10.1103/PhysRevMaterials.8.074006}
}

@article{PhysRevB.103.214445,
  title = {Yb delafossites: Unique exchange frustration of $4f$ spin-$\frac{1}{2}$ moments on a perfect triangular lattice},
  author = {Schmidt, B. and Sichelschmidt, J. and Ranjith, K. M. and Doert, Th. and Baenitz, M.},
  journal = {Phys. Rev. B},
  volume = {103},
  issue = {21},
  pages = {214445},
  numpages = {18},
  year = {2021},
  month = {Jun},
  publisher = {American Physical Society},
  doi = {10.1103/PhysRevB.103.214445},
  url = {https://link.aps.org/doi/10.1103/PhysRevB.103.214445}
}

@article{Mackenzie_2017,
doi = {10.1088/1361-6633/aa50e5},
url = {https://doi.org/10.1088/1361-6633/aa50e5},
year = {2017},
month = {jan},
publisher = {IOP Publishing},
volume = {80},
number = {3},
pages = {032501},
author = {Mackenzie, A P},
title = {The properties of ultrapure delafossite metals},
journal = {Reports on Progress in Physics}
}

@Article{Marquardt2006,
author={Marquardt, Meagen A.
and Ashmore, Nathan A.
and Cann, David P.},
title={Crystal chemistry and electrical properties of the delafossite structure},
journal={Thin Solid Films},
year={2006},
month={Feb},
day={01},
volume={496},
number={1},
pages={146-156},
issn={0040-6090},
url={https://www.sciencedirect.com/science/article/pii/S0040609005015038}
}

@Article{Mazzola2018,
author={Mazzola, Federico
and Sunko, Veronika
and Khim, Seunghyun
and Rosner, Helge
and Kushwaha, Pallavi
and Clark, Oliver J.
and Bawden, Lewis
and Markovi{\'{c}}, Igor
and Kim, Timur K.
and Hoesch, Moritz
and Mackenzie, Andrew P.
and King, Phil D. C.},
title={Itinerant ferromagnetism of the Pd-terminated polar surface of PdCoO2},
journal={Proceedings of the National Academy of Sciences},
year={2018},
month={Dec},
day={18},
publisher={Proceedings of the National Academy of Sciences},
volume={115},
number={51},
pages={12956-12960},
doi={10.1073/pnas.1811873115},
url={https://doi.org/10.1073/pnas.1811873115}
}

@article{VANSETTEN201839,
title = {The PseudoDojo: Training and grading a 85 element optimized norm-conserving pseudopotential table},
journal = {Computer Physics Communications},
volume = {226},
pages = {39-54},
year = {2018},
issn = {0010-4655},
doi = {https://doi.org/10.1016/j.cpc.2018.01.012},
url = {https://www.sciencedirect.com/science/article/pii/S0010465518300250},
author = {M.J. {van Setten} and M. Giantomassi and E. Bousquet and M.J. Verstraete and D.R. Hamann and X. Gonze and G.-M. Rignanese}
}

@article{PhysRevB.57.1505,
  title = {Electron-energy-loss spectra and the structural stability of nickel oxide:  An LSDA+U study},
  author = {Dudarev, S. L. and Botton, G. A. and Savrasov, S. Y. and Humphreys, C. J. and Sutton, A. P.},
  journal = {Phys. Rev. B},
  volume = {57},
  issue = {3},
  pages = {1505--1509},
  numpages = {0},
  year = {1998},
  month = {Jan},
  publisher = {American Physical Society},
  doi = {10.1103/PhysRevB.57.1505},
  url = {https://link.aps.org/doi/10.1103/PhysRevB.57.1505}
  
}

@article{Anders2022YF3HoF3,
  author  = {Anders, J. and Limberg, N. and Paulus, B.},
  title   = {First Principle Surface Analysis of {YF3} and Isostructural {HoF3}},
  journal = {Materials},
  year    = {2022},
  month   = sep,
  volume  = {15},
  number  = {17},
  pages   = {6048},
  doi     = {10.3390/ma15176048},
  pmid    = {36079428},
  pmcid   = {PMC9457200}
}

@article{PhysRevMaterials.2.025001,
  title = {Electronic structure of lanthanide scandates},
  author = {Mizzi, Christopher A. and Koirala, Pratik and Marks, Laurence D.},
  journal = {Phys. Rev. Mater.},
  volume = {2},
  issue = {2},
  pages = {025001},
  numpages = {7},
  year = {2018},
  month = {Feb},
  publisher = {American Physical Society},
  doi = {10.1103/PhysRevMaterials.2.025001},
  url = {https://link.aps.org/doi/10.1103/PhysRevMaterials.2.025001}
}

@misc{brooks2026,
      title={Tunable inter-bilayer magnetic correlations and candidate multipolar physics in the van der Waals oxyhalides DyOCl, DyOBr, and DyOI}, 
      author={F. C. Brooks and X. Bai and J. Bacsa and V. O. Garlea and S. Calder and N. Butch and M. B. Stone and M. Mourigal},
      year={2026},
      eprint={2608.19421},
      archivePrefix={arXiv},
      primaryClass={cond-mat.str-el},
      url={https://arxiv.org/abs/2608.19421}, 
}

\end{document}